\documentclass[11pt]{article}
\usepackage[a4paper,top=28mm,bottom=28mm,left=24mm,right=24mm]{geometry}
\usepackage[T1]{fontenc}
\usepackage{lmodern,microtype,amsmath,amssymb,amsthm,booktabs,tabularx}
\usepackage{xcolor,needspace}
\usepackage[colorlinks=true,linkcolor=blue!45!black,citecolor=blue!45!black,urlcolor=blue!45!black]{hyperref}
\hypersetup{pdftitle={Some Problems Are Relative-Incomplete and as Hard as Self-Referential K-SAT},pdfauthor={Zhiguo Fu, Tian Liu, and Ke Xu}}
\newtheorem{theorem}{Theorem}[section]
\newtheorem{lemma}[theorem]{Lemma}
\newtheorem{corollary}[theorem]{Corollary}
\newtheorem{proposition}[theorem]{Proposition}
\theoremstyle{definition}
\newtheorem{definition}[theorem]{Definition}
\DeclareMathOperator{\viol}{viol}
\newtheorem{assumption}[theorem]{Assumption}
\newtheorem{example}[theorem]{Example}

\newcommand{\SRK}{\textnormal{\textsf{SRK-ESH}}}
\newcommand{\NAE}{\operatorname{NAE}}
\newcommand{\poly}{\operatorname{poly}}
\newcommand{\eps}{\varepsilon}
\newcommand{\calE}{\mathcal E}
\title{Some Problems Are Relative-Incomplete\\and as Hard as Self-Referential $K$-SAT}
\author{Zhiguo Fu$^{1}$ \qquad Tian Liu$^{2}$ \qquad Ke Xu$^{3}$\\[5pt]
\small $^{1}$School of Information Science and Technology,\\
\small Northeast Normal University, Changchun, China\\
\small \texttt{fuzg432@nenu.edu.cn}\\[4pt]
\small $^{2}$School of Computer Science, Peking University, Beijing, China\\
\small \texttt{lt@pku.edu.cn}\\[4pt]
\small $^{3}$State Key Lab of Complex and Critical Software Environment,\\
\small Beihang University, Beijing, China\\
\small \texttt{kexu@buaa.edu.cn}}
\date{\today}
\begin{document}
\maketitle
\begin{abstract}
Can a reduction preserve both the logical mechanism behind computational
hardness and its computational consequences? We address this question
by reducing logarithmic-width self-referential $K$-SAT to NAE-SAT, Hitting
Set, Set Splitting, Set Cover, Hypergraph Independent Set, and 0--1
integer feasibility. The encoding of every assignment violates exactly
one target constraint per falsified clause and no others. The reductions
preserve solution-dependent blocking and relative incompleteness. If a
uniquely satisfiable mother formula has $r$ legal blocking positions,
any observation of fewer than $r$ indexed constraints in its image is
compatible with both feasible and infeasible images.
With logarithmic blocks, the source family and its six canonical images
are mutually reducible in quasipolynomial time, and each target parameter $n$
satisfies $n=N+o(N)$ for $N$ source variables. The seven optimal exponential
rates therefore coincide unconditionally, each measured in its own
natural parameter. Under the self-referential $K$-SAT
exhaustive-search hypothesis (\SRK) in one fixed logarithmic-width
regime, the common rate is $1$. For the six target problems, this rules
out uniform deterministic algorithms running in $2^{(1-\delta)n}B^{O(1)}$
time on all inputs for any fixed $\delta\in(0,1)$. Here $n$ counts binary
variables, elements, vertices, or available sets, and $B$ is the binary
input length.
\end{abstract}

\section{Introduction}
Cook and Levin independently laid the foundations of NP-completeness, and
Karp used polynomial-time reductions to establish the NP-completeness of
a range of combinatorial problems~\cite{cook,levin,karp}. A reduction
explains how hardness passes from one problem to another: an algorithm
for the target also solves the source after a polynomial-time
transformation. Under this criterion, every NP-complete problem is among
the hardest problems in NP. A polynomial-time algorithm for any one of
them, including 3SAT, would give a polynomial-time algorithm for all of
NP. NP-completeness alone, however, does not explain what makes
particular instances of these problems hard to solve.

It also leaves open how much time a solution requires. Assuming
$\mathrm{P}\ne\mathrm{NP}$, NP-completeness rules out polynomial-time
algorithms, but it does not distinguish quasipolynomial, subexponential,
exponential, and near-exhaustive running times. The Exponential Time
Hypothesis (ETH) sought a sharper classification for 3SAT by postulating
that it has no algorithm running in subexponential time in the number
of variables~\cite{ip,ipz}. A recent OpenAI preprint reports a
deterministic subexponential-time algorithm for fixed-width
SAT~\cite{openai-eth}. Applied to 3SAT, the reported bound contradicts
ETH. It shows how far one can improve on exhaustive search while leaving
the optimal running time of 3SAT open.

Xu and Zhou~\cite{xu} argue that the first priority in the study of
computational hardness should be to determine when exhaustive search
cannot be avoided. For SAT on $N$ variables, exhaustive search examines up
to $2^N$ assignments. We measure an improvement by asking whether an
algorithm can save a fixed fraction of the exponent, running in
$2^{(1-\delta)N}$ time up to polynomial factors for some constant
$\delta>0$. An instance family on which every such saving is impossible
would provide a benchmark at the exhaustive-search scale. To use that
benchmark for other problems, one would need reductions that preserve
the saving when a target algorithm is applied to the source.

Fang et al.~\cite{fang} proposed a candidate benchmark in their study of
self-referential $K$-SAT. Their random model has $N$ variables, clause
width $K=\Theta(\log N)$, and $M=\Theta(N^{2+\varepsilon})$ clauses
for fixed $\varepsilon>0$. In a uniquely satisfiable mother formula,
a redundant clause can be replaced by one that blocks its unique
solution, producing an unsatisfiable companion. For every permitted
local observation of a good mother, there is a companion that agrees
with it at every observed position. Fang et al. proposed the
self-referential $K$-SAT exhaustive-search hypothesis (\SRK), which
rules out every fixed proportional saving in the exponent for uniform
deterministic algorithms on the designated promise family. Luo and
Xu~\cite{luo-xu} introduced \emph{relative incompleteness} as a unified
framework for G\"odelian incompleteness and the local indistinguishability
of self-referential $K$-SAT instances. In the latter setting, the same local
observation is consistent with opposite answers to the global satisfiability
question. This logical obstruction motivates
\SRK, which concerns the running time of algorithms given the entire
formula.

We argue that the study of computational hardness should begin by
identifying its source and then ask how it carries over to other
problems. Computational problems of very different forms may owe
their difficulty to a common logical structure. To investigate this
possibility, we seek reductions with two properties, \emph{structure preservation} and \emph{scale
preservation}. The former preserves the logical mechanism behind
hardness. The latter preserves the exponential scale of the search
space at subexponential reduction cost.

Even a factor of two in the search parameter matters. If $N$ source variables
become $n=2N$ target elements, a target algorithm running in $2^{n/2}$
time still takes $2^N$ time on the reduced instance. Our set-system
reductions encode blocks of assignments by equal-cardinality subsets.
For every fixed $\gamma>0$, the block size can be chosen so that the
number of target elements or available sets is at most
$(1+\gamma)N+O(1)$. Larger blocks increase the number of constraints
needed to encode a clause. For fixed block size, however, a clause of
width $K$ generates at most $2^{O(K)}$ constraints. The logarithmic
width and polynomial clause count of the source therefore keep the
output polynomial in $N$. Section~\ref{sec:cnf-relation} relates \SRK\ in this regime to the
general CNF-SAT exhaustive-search hypothesis.

\enlargethispage{\baselineskip}
Structure preservation goes beyond controlling the scale of the search
space. Polynomial-time reductions in NP-completeness theory establish
relative hardness among problems without requiring that the underlying
mechanism of hardness be identified or preserved. Fang et al.~\cite[Sec.~7.1]{fang}
distinguish two approaches to computational hardness, tracing class
separation to Turing and instance indistinguishability to G\"odel.
The former emphasizes the computational resources required to solve
problems, while the latter seeks to explain how hardness arises in
concrete instances. Bringing these two approaches together leads to
the following question. \emph{Can a reduction preserve the very
mechanism that gives rise to hardness?}
\Needspace{7\baselineskip}
\paragraph{Main results.}
\emph{Structure preservation.}
Each source clause contributes a separate group of indexed target
constraints. Each falsified clause contributes exactly one violation
in its group, and each satisfied clause contributes none
(Theorem~\ref{thm:violations}). If a uniquely satisfiable mother has $r$ legal blocking positions,
any observation of fewer than $r$ constraints in its image leaves
at least one such group unobserved. An infeasible companion image
therefore agrees with the feasible image on every observed constraint
(Theorem~\ref{thm:relative}). Thus the reductions preserve relative
incompleteness and transfer an unconditional lower bound on the number
of indexed constraints that must be observed to determine feasibility.
Moreover, when a redundant clause is
replaced on the same variables to block the unique solution, the
witness encoding that solution violates exactly one target constraint
(Corollary~\ref{cor:single-constraint}).

\emph{Scale preservation and exponential-rate equivalence.}
With fixed blocks, polynomial-time conversions among the source family
and its six canonical images preserve any fixed saving in the exponent
measured in source variables (Proposition~\ref{prop:image-transfer}).
With logarithmic blocks, the conversions take quasipolynomial time and
each natural parameter satisfies $n_i=N+o(N)$. Let $\sigma_i$ denote
the optimal exponential rate of uniform deterministic algorithms on
family $i$, measured in $n_i$, with $i=0$ for the source.
Corollary~\ref{cor:rates} gives
\[
  \sigma_0=\sigma_1=\cdots=\sigma_6.
\]

\emph{Consequences of \SRK.}
The reductions establish this equality unconditionally.
Since $\log B=o(n_i)$ on these images, polynomial factors in the input
length do not affect the rates. Under \SRK, the common rate is $1$ (Corollary~\ref{cor:common-rate}).
Since each image family is a restriction of its target problem,
the same hypothesis yields the following worst-case bounds.

\begin{corollary}[Near-exhaustive time exclusions]\label{cor:main}
Assume \SRK\ for one fixed source regime
$(\eps,\lambda)$ with $\eps,\lambda>0$. For every fixed
$\delta\in(0,1)$, none of NAE-SAT, Hitting Set, Set Splitting,
Set Cover, 0--1 integer linear programming feasibility, and Hypergraph
Independent Set has a uniform deterministic algorithm with worst-case
time $O(2^{(1-\delta)n}B^{O(1)})$ on all inputs. The parameter $n$
is the number of Boolean variables for NAE-SAT and integer programming,
the number of available sets for Set Cover, and the universe or vertex
count for the remaining problems. Here $B$ is the input length in bits.
\end{corollary}

All six problems have elementary $2^n\poly(B)$ exhaustive-search
algorithms. The corollary excludes a fixed proportional saving relative
to this scale; it is obtained by transferring such a saving back to the
source. Table~\ref{tab:summary} records the parameter for each target.

\begin{table}[htbp]
\centering\small
\caption{Parameters of the reductions from the $N$-variable source.
For the block encodings, $q=\lfloor\log_2\binom{b}{\lfloor b/2\rfloor}\rfloor$
and $g=\lceil N/q\rceil$. The output size is polynomial for fixed $b$
and at most quasipolynomial for $b=\Theta(\log N)$.}
\label{tab:summary}
\renewcommand{\arraystretch}{1.2}
\begin{tabularx}{\textwidth}{@{}l X l@{}}
\toprule
Target & Meaning of the exponent parameter $n$ & Value\\
\midrule
NAE-SAT & Boolean variables & $N+1$\\
Hitting Set & Universe elements & $bg$\\
Set Splitting & Universe elements & $bg+2$\\
Set Cover & Available sets & $bg$\\
0--1 ILP feasibility & Binary variables & $N$\\
Hypergraph Independent Set & Vertices & $bg$\\
\bottomrule
\end{tabularx}
\end{table}

\paragraph{Solution-space encoding.}
The six reductions encode all $2^N$
assignments in the sense of Definition~\ref{def:encoding}, including those that falsify some clauses. For example,
if an assignment falsifies three clauses, its Hitting Set encoding
misses exactly three indexed sets, even when each clause generates
many sets. With logarithmic blocks, the full target search space
has size $2^{N+o(N)}$.

NAE-SAT uses one reference variable shared by all constraints. For Hitting
Set, assignments to $q$ variables are encoded by equally sized subsets of
a $b$-element block, with $b/q$ approaching one as the fixed block size
increases. The resulting fixed occupancies support a two-anchor reduction
to Set Splitting. Incidence duality preserves the parameter in Set Cover,
and complementation gives Hypergraph Independent Set. Clause inequalities
give a 0--1 integer program on the original $N$ variables. For fixed block sizes, each construction
produces one explicitly encoded instance in polynomial time.

\paragraph{Related work and contribution.}
Impagliazzo and Paturi~\cite{ip} studied the exponential complexity of
fixed-width SAT; Impagliazzo, Paturi, and Zane~\cite{ipz} developed
sparsification and subexponential reduction families. Fine-grained
reductions track how an algorithmic improvement transfers between
problems~\cite{vw}. Schaefer's classification~\cite{schaefer} supplies
the classical constraint-satisfaction background for NAE relations.
Structural restrictions have also been studied to determine when
NP-complete problems become tractable. Lu et al.~\cite{LuLTLX14}, for
example, investigated Set Cover, Set Packing, and Hitting Set on
tree-convex and tree-like set systems. Here we ask which structural
restrictions preserve near-exhaustive hardness.

Zhou~\cite{zhou26} derives quadratic-time barriers for longest common
subsequence, edit distance, and restricted variants of dynamic time
warping from \SRK, using a split-and-list reduction to Orthogonal
Vectors followed by sequence reductions. Our reductions preserve
near-exhaustive exponential-time barriers for six target problems with
arbitrarily small proportional overhead in the number of selection
coordinates. Together, these results illustrate how the same source
hypothesis supports quantitative hardness transfers at both polynomial
and exponential time scales.

Our block constructions specialize those of Cygan et
al.~\cite{cygan}. Their Hitting Set encoding already preserves the
number of solutions and explicitly bounds the dependence on clause
width. We evaluate this dependence in the fixed logarithmic-width
regime of \SRK\ and track the resulting image families. Their color
anchors, applied to the known occupancies of these encoded blocks,
give a single Set Splitting instance. Table~\ref{tab:cygan-comparison}
compares the premises, constructions, and solution correspondences.
Set Cover and Hypergraph Independent Set follow through incidence
duality and complementation. The integer-programming construction
uses the clause-inequality representation familiar from pseudo-Boolean
constraint solving~\cite{een}.

\begin{table}[!htb]
\centering\small
\caption{Comparison with Cygan et al.~\cite[Sections~2--3]{cygan}.
The construction comparison concerns their SAT--Hitting Set--Set
Splitting route. Here $N,M$ denote source variables and clauses;
$b,q,g$ are defined in Section~\ref{sec:hit}.}
\label{tab:cygan-comparison}
\renewcommand{\arraystretch}{1.12}
\setlength{\tabcolsep}{5pt}
\begin{tabularx}{\textwidth}{@{}>{\raggedright\arraybackslash}p{0.16\textwidth}>{\raggedright\arraybackslash}X>{\raggedright\arraybackslash}X@{}}
\toprule
Aspect & Cygan et al. & This paper\\
\midrule
Source premise &
SETH; limiting growth-rate equivalences. &
\SRK\ on one fixed self-referential promise family; conditional
transfers to target image families.\\
\addlinespace[3pt]
Computational model &
Bounded-error randomized algorithms. &
Uniform deterministic algorithms, matching the source premise.\\
\addlinespace[3pt]
Width and density &
Fixed $k$ and density bound $c(k)$ in the sparse formulation;
then $k\to\infty$. &
$K_N=\Theta(\log N)$ and $M_N=\Theta(N^{2+\eps})$.
Hitting Set and Set Splitting have rank $O_b(\log n)$ for fixed $b$
and $O(\log^2 n)$ for $b=\Theta(\log N)$.\\
\addlinespace[3pt]
Hitting Set output &
With $p'=p+2\lceil\log_2p\rceil$, universe size $p'N/p$;
at most $2^{p'}N/p+M2^{p'k}$ sets in their bound. &
Universe size $bg\le(b/q)N+b$; at most $2g2^b+M2^{qK_N}$ sets.
For fixed $b$, the latter is
$O_{b,\eps,\lambda}(N^{2+\eps+q(1+\eps)})$.\\
\addlinespace[3pt]
Reduction type &
One Hitting Set instance; the general Set Splitting step enumerates
block occupancies. For $h$ elements in blocks of size $a$, at most
$(a+1)^{h/a}$ instances. &
One instance per step, of polynomial size for fixed $b$ and at most
quasipolynomial size for $b=\Theta(\log N)$. Known occupancies give one
Set Splitting instance on $bg+2$ elements.\\
\addlinespace[3pt]
Solution correspondence &
Parsimonious Hitting Set encoding; counting/parity correspondences
with a fixed color orientation. &
Explicit bijections, including the partial last block. Unique-SAT
maps to one feasible hitting set and, with fixed anchors, one
splitting; without fixed anchors there are two labeled colorings.\\
\addlinespace[3pt]
Set Cover parameter &
Universe size in their dynamic-programming lower-bound program. &
Number of available sets. By incidence duality, the maximum element
frequency equals the Hitting Set rank in both regimes.\\
\bottomrule
\end{tabularx}
\end{table}

The near-exhaustive time lower bounds use \SRK\ as stated in
\cite[Section~7.2, Assumption~1]{fang} for one fixed source regime.
Section~\ref{sec:source} specifies that premise and proves the exponent
transfer lemma. Sections~\ref{sec:nae}--\ref{sec:split} develop the three
initial reductions. Section~\ref{sec:extensions} gives the remaining
consequences. Section~\ref{sec:relative} proves relative incompleteness and
preservation of violation counts, then compares the seven optimal
exponential rates.
Section~\ref{sec:discussion} compares our approach to hardness transfer
with that of NP-completeness theory and examines how recent algorithmic
advances apply to self-referential instances.
Section~\ref{sec:conclusion} concludes with a question
about time lower bounds for specific algorithms.

\section{The Source Premise and Exponent Transfer}\label{sec:source}
\subsection{Source family and computational model}
Write $N$ for the source variable count, $n$ for the target parameter,
and $B_0,B$ for their explicit binary encoding lengths. The notation
$O^*(\cdot)$ suppresses a fixed polynomial in the relevant input length.
For the targets considered here, $n$ binary selection coordinates give
a natural candidate space of size $T=2^n$: assignments, subsets, or
two-colorings. Following the search-space viewpoint of~\cite{xu}, we
call a time barrier near-exhaustive when it excludes
$O(T^c B^{O(1)})$ for every fixed $c<1$. This is a running-time
criterion; it does not require an algorithm to enumerate candidates
literally, and allows savings such as $T/\operatorname{polylog} T$. The parameter
counts the available binary choices, not the number of feasible solutions.
The hardness transfers use uniform deterministic algorithms.
All logarithms
in coding estimates are base two; $\ln$ denotes the natural logarithm.

Fix $\eps>0$ and $\lambda>0$. The source parameters are
\begin{align}
 K_N&=\lceil(1+\eps)\log_2N\rceil,\label{eq:source-width}\\
 M_N&=\left\lfloor
 \frac{N\ln2-\ln\lambda}{-\ln(1-2^{-K_N})}
 \right\rfloor=\Theta(N^{2+\eps}).\label{eq:source-density}
\end{align}
Consequently $B_0=O(M_NK_N\log(N+1))=N^{O(1)}$.
Let $\mathcal P_N$ denote the full source promise family specified
in~\cite[Section~7.2]{fang} in this parameter regime. It consists of
uniquely satisfiable mother formulas and their legal unsatisfiable
self-referential companions. If $s$ is a mother's unique solution
and deleting a redundant clause $D$ preserves uniqueness, then
replacing $D$ by the clause on the same variables falsified by $s$
produces such a companion. This preserves the unsigned incidence
structure. The input is an individual formula, without $s$ or a
label specifying which member of a pair it is.

\begin{assumption}[\SRK\ in the fixed regime; Fang et al.~\cite{fang}]
\label{ass:source}
For every $\delta\in(0,1)$, no uniform deterministic algorithm $A$
correct on $\mathcal P=\bigcup_N\mathcal P_N$ satisfies
\[
 \max_{F\in\mathcal P_N}T_A(F)
 =O^*(2^{(1-\delta)N})
\]
for all sufficiently large $N$.
\end{assumption}

The near-exhaustive time bounds assume \SRK\ for the full promise
family in one fixed parameter regime. Running times are worst-case
bounds on explicitly encoded inputs.

\subsection{Relation to a general CNF-SAT hypothesis}
\label{sec:cnf-relation}
We use $\mathsf{CNF\text{-}ESH}$ to denote the following general
CNF-SAT exhaustive-search hypothesis, measured by the number of
variables. The input length remains explicit in the running-time bound.

\begin{assumption}[General CNF-SAT exhaustive-search hypothesis]
\label{ass:cnf}
For every fixed $\delta\in(0,1)$, no uniform deterministic algorithm
decides satisfiability of all explicitly encoded CNF formulas with $N$
variables and binary encoding length $B$ in time
\[
 O\bigl(2^{(1-\delta)N}B^{O(1)}\bigr).
\]
\end{assumption}

\begin{proposition}[Implication to general CNF-SAT hardness]
\label{prop:cnf-implication}
For any fixed source regime in Assumption~\ref{ass:source},
\[
 \SRK\ \Longrightarrow\ \textnormal{\textsf{CNF-ESH}}.
\]
\end{proposition}
\begin{proof}
Suppose an algorithm decides all CNF formulas in time
$O(2^{(1-\delta)N}B^{O(1)})$ for some fixed $\delta\in(0,1)$.
Restrict it to $\mathcal P_N$. It is correct on every promised input,
and $B_0=N^{O(1)}$ gives running time
$2^{(1-\delta)N}N^{O(1)}=O^*(2^{(1-\delta)N})$ on that family.
This contradicts Assumption~\ref{ass:source}.
\end{proof}

The restriction argument uses only the polynomial encoding length of
the promise family. The reductions also use its width and density.

For fixed block parameters, the set-system encodings enumerate at most
$2^{O(K_N)}$ patterns per source clause. Logarithmic width makes this
quantity polynomial in $N$, and polynomial density keeps the entire
output polynomial in size. Construction time and the target algorithm's
polynomial input-length factor then contribute only $O(\log N)$ to
the exponent. The remaining task is to keep the target's number of
selection coordinates arbitrarily close to $N$.

\subsection{Targets and a transfer lemma}
A clause is a set of signed literals with no complementary pair.
Tautological CNF clauses and repeated literals can be removed.
Empty clauses and the empty conjunction can be handled directly.
An NAE constraint is satisfied when its literal values contain both
zero and one. NAE-SAT allows positive and negative literals.
Hitting Set takes a finite universe $U$, a family
$\calE\subseteq2^U$, and an integer $t$; it asks for
$H\subseteq U$ with $|H|\le t$ and $H\cap E\ne\varnothing$
for every $E\in\calE$. Set Splitting asks for a two-coloring of $U$
under which every member of $\calE$ has both colors. Its rank is
$\max_{E\in\calE}|E|$. It is exactly the positive-literal version
of NAE-SAT. All set systems are explicitly listed.

\begin{lemma}[Transfer with arbitrarily small overhead]\label{lem:transfer}
Suppose that for every fixed $\gamma>0$ there is a deterministic
polynomial-time many-one reduction from the source promise to a
problem $Q$, with target parameter
\[
 n\le(1+\gamma)N+O_\gamma(1)
\]
and target length \emergencystretch=1em\relax $B=N^{O_\gamma(1)}$. Under
Assumption~\ref{ass:source}, $Q$ has no uniform deterministic
$O(2^{(1-\delta)n}B^d)$-time algorithm for any fixed
$\delta\in(0,1)$ and fixed $d\ge0$.
\end{lemma}
\begin{proof}
Given such an algorithm, choose a fixed $\gamma>0$ with
$(1-\delta)(1+\gamma)<1$. Compose the corresponding fixed reduction
with the algorithm. The source running time, including construction,
is at most
\[
 N^{O_\gamma(1)}+
 2^{(1-\delta)(1+\gamma)N+O_\gamma(\log N)}.
\]
Writing $\alpha=1-(1-\delta)(1+\gamma)>0$, the total time is
$O(2^{(1-\alpha/2)N})$ for all sufficiently large $N$, contrary to
Assumption~\ref{ass:source}.
The reduction parameter depends on the alleged algorithm's constant
saving, not on the input, so the composition remains uniform.
\end{proof}

For each fixed target saving, the block parameters and the polynomial
degree are fixed. The degree may depend on $\gamma$.

\subsection{Solution-space encoding}
Write $F=\bigwedge_{j=1}^M C_j$ on $N$ variables. For a family $B$
of indexed constraints and a candidate $y$, let $\viol_B(y)$ count
the positions in $B$ whose constraints $y$ violates. Equal constraints
at different positions count separately. We write $\viol_F(a)$ and
$\viol_{R(F)}(y)$ for the counts over the respective full instances.

\begin{definition}[Solution-space encoding]\label{def:encoding}
Partition the indexed constraints of $R(F)$ into a group $B_{\mathrm{enc}}$ of
encoding constraints and one group $B_j$ for each clause $C_j$.
A solution-space encoding is a bijection $E$ from $\{0,1\}^N$ to
the target candidates satisfying $B_{\mathrm{enc}}$ and the prescribed cardinality
bounds, with any stated symmetry normalization, such that
\[
 a\models C_j \quad\Longleftrightarrow\quad
 \viol_{B_j}(E(a))=0
 \qquad (a\in\{0,1\}^N,\ 1\le j\le M).
\]
\end{definition}

A falsified clause may in principle cause several violations in its
group. Theorem~\ref{thm:violations} shows that each of the six
constructions gives exactly one. The count concerns encoded candidates.
An arbitrary target candidate may also violate the encoding constraints.

\section{NAE-SAT with One Shared Variable}\label{sec:nae}
One shared reference bit converts all source clauses into NAE
constraints, increasing the variable count by one.
\begin{proposition}[Shared-variable construction]\label{prop:nae}
Let $F$ be a CNF on $N$ variables with $M$ nonempty clauses of
width at most $K$. In polynomial time one can construct an
equisatisfiable NAE formula on $N+1$ variables with $M$ constraints
of width at most $K+1$.
\end{proposition}
\begin{proof}
Introduce one fresh variable $z$. Replace each clause
$C=(\ell_1\vee\cdots\vee\ell_r)$ by
\[
 \NAE(\ell_1,\ldots,\ell_r,z).
\]
If an assignment satisfies $F$, extend it by $z=0$. Each constraint
contains a true original literal and the false literal $z$, hence
is NAE-satisfied. Conversely, an NAE-satisfying assignment with
$z=0$ makes at least one original literal true in every clause.
If instead $z=1$, complement all variables, including $z$.
The truth value of each signed literal is complemented, so all NAE
constraints remain satisfied, and the new value of $z$ is zero.
This reduces to the preceding case. The counts follow directly.
\end{proof}

\begin{example}[The common reference value]
For a three-literal clause, the construction is
\[
 (x_1\vee\neg x_2\vee x_3)\ \longmapsto\
 \NAE(x_1,\neg x_2,x_3,z).
\]
With $z=0$, the triple $(0,0,0)$
of original literal values is forbidden, while $(1,1,1)$ is allowed:
the new coordinate supplies the required zero. The same $z$ works
for all clauses, so there is no per-clause variable cost.
\end{example}

Fixing $z=0$ gives a bijection between the satisfying assignments
of the two formulas. Without fixing $z$, each source assignment
corresponds to a complementary pair of NAE assignments.
Replacing a clause changes only its NAE constraint, which the
normalized assignment violates precisely when it falsifies the new clause.

\begin{theorem}[Near-exhaustive hardness of NAE-SAT]\label{thm:nae}
Under Assumption~\ref{ass:source}, NAE-SAT has no uniform deterministic
$O(2^{(1-\delta)n}B^{O(1)})$-time algorithm for any fixed
$\delta\in(0,1)$. This exclusion already holds on the image family
with $n=N+1$, $M_N$ constraints, and width $K_N+1=O(\log n)$.
\end{theorem}
\begin{proof}
Apply Proposition~\ref{prop:nae} to the source formula. The target
length is polynomial in $N$, and a target algorithm with saving
$\delta$ gives source time
$2^{(1-\delta)(N+1)}N^{O(1)}=O^*(2^{(1-\delta)N})$.
This violates Assumption~\ref{ass:source}.
\end{proof}

\section{Hitting Set by Equal-Cardinality Block Encoding}\label{sec:hit}
We use the block encoding of Cygan et al.~\cite[Section~3.2]{cygan}
to approach one target selection coordinate per source variable.
The analysis below accounts for the partial last block and the
width-dependent cost of enforcing clauses.

\subsection{Encoding assignments with little overhead}
Fix an integer $b\ge4$ and put
\begin{equation}\label{eq:block}
 s=\lfloor b/2\rfloor,\qquad
 q=\left\lfloor\log_2\binom bs\right\rfloor.
\end{equation}
The central binomial coefficient is the largest one, so
$\binom bs\ge2^b/(b+1)$. Consequently
\begin{equation}\label{eq:ratio}
 b-\log_2(b+1)-1\le q\le b,
 \qquad \frac bq\longrightarrow1.
\end{equation}
Partition the original variables into $g=\lceil N/q\rceil$ nonempty
blocks $V_i$ of sizes $q_i\le q$, all but possibly the last having
size $q$. Create disjoint sets $U_i$ of $b$ new elements each.
By~\eqref{eq:block}, choose an injection
\begin{equation}\label{eq:code}
 \psi_i:\{0,1\}^{V_i}\longrightarrow\binom{U_i}s.
\end{equation}
For uniformity, order assignments and $s$-subsets lexicographically
and match assignments to the first $2^{q_i}$ subsets. This explicitly
handles the last block without adding unconstrained source variables.
The target universe and budget are
\begin{equation}\label{eq:hit-size}
 U=\mathop{\dot\bigcup}_{i=1}^g U_i,\qquad
 n=bg\le\frac bqN+b,\qquad t=gs.
\end{equation}

\subsection{The three types of sets}
Construct $\calE$ by adding the following sets; duplicates may be
discarded or retained.

\paragraph{Occupancy sets.}
For every $i$, add all $(b-s+1)$-element subsets of $U_i$.
Hitting these sets requires at least $s$ chosen elements in $U_i$.

\paragraph{Code-validity sets.}
For every $s$-subset $S\subseteq U_i$ outside the image of $\psi_i$,
add $U_i\setminus S$. Among choices of exactly $s$ elements in
$U_i$, this set rules out precisely $S$.

\paragraph{Clause sets.}
For a source clause $C$, let $I(C)$ be the indices of its variable
blocks. Define
\[
 A_i(C)=\{a\in\{0,1\}^{V_i}:
             a\text{ falsifies every literal of }C\text{ in }V_i\}.
\]
For every tuple $(a_i)_{i\in I(C)}\in\prod_{i\in I(C)}A_i(C)$, add
\begin{equation}\label{eq:clause-set}
 E(C,(a_i))=\bigcup_{i\in I(C)}(U_i\setminus\psi_i(a_i)).
\end{equation}
These sets exclude exactly the combinations of block assignments
that falsify $C$.

\begin{example}[A four-element block]\label{ex:block}
Take $b=4$, $s=2$, $q=2$, and name the block elements
$a,b,c,d$. One possible code is
\[
 00\mapsto\{a,b\},\quad 01\mapsto\{a,c\},\quad
 10\mapsto\{a,d\},\quad 11\mapsto\{b,c\}.
\]
All triples are occupancy sets. The unused codewords $\{b,d\}$ and
$\{c,d\}$ yield the code-validity sets $\{a,c\}$ and $\{a,b\}$.
For the clause $(x_1\vee x_2)$ inside this block, the only falsifying
assignment is $00$, so its clause set is $\{c,d\}$. Of the four
valid codewords, precisely the codeword for $00$ misses this set.
This small block illustrates correctness; the ratio $b/q=2$ here is
not the asymptotic overhead used for the lower bound.
\end{example}

\begin{lemma}[Encoding correctness]\label{lem:hit-correct}
The map $a\mapsto H(a)=\bigcup_i\psi_i(a|_{V_i})$ is a bijection
between satisfying assignments of $F$ and hitting sets of
$(U,\calE)$ of size at most $t=gs$. Every such hitting set has
exactly $s$ elements in each block.
\end{lemma}
\begin{proof}
If a set $H$ has fewer than $s$ elements in $U_i$, its complement
in that block contains at least $b-s+1$ elements and hence contains
an occupancy set missed by $H$. Thus every hitting set has at least
$s$ elements per block. The budget $gs$ forces equality in every block.
For two $s$-subsets $S,T$ of $U_i$,
\begin{equation}\label{eq:equal-size}
 T\cap(U_i\setminus S)=\varnothing
 \quad\Longleftrightarrow\quad T=S.
\end{equation}
The code-validity sets therefore force the choice in each block
to be the code of a unique assignment. This proves that any feasible
hitting set has the form $H(a)$ for a unique global assignment $a$.

Every $H(a)$ hits the occupancy and code-validity sets. By the
disjointness of the blocks and~\eqref{eq:equal-size}, it misses
$E(C,(a_i))$ if and only if $a|_{V_i}=a_i$ for every $i\in I(C)$.
If $a$ falsifies $C$, its restrictions form an enumerated tuple and
the corresponding set is missed. If $a$ satisfies $C$, they cannot
equal any enumerated tuple in all those blocks, so every clause set
for $C$ is hit. Applying this to all clauses proves the bijection.
\end{proof}

A replacement on the same variables changes only the group of sets
for that clause. If the replacement blocks the unique assignment, its
hitting set misses exactly one member of the new group, indexed by
the restrictions of that assignment to the blocks touched by the clause.

\subsection{Cost at logarithmic width}
\begin{lemma}[Explicit output bound]\label{lem:hit-cost}
For a formula with $N$ variables, $M$ clauses, and maximum width
$K\ge1$, the construction has $n=b\lceil N/q\rceil$ elements and
at most
\begin{equation}\label{eq:number-sets}
 m_H\le 2g2^b+M2^{qK}
\end{equation}
listed sets. Their rank is at most
\begin{equation}\label{eq:rank}
 r_H\le\max\{b-s+1,(b-s)K\}\le b(K+1).
\end{equation}
Its binary length is
$O((n+m_H(r_H+1)+1)\log(n+2))$.
The construction time is polynomial in the source length, $n$, and
the displayed enumeration bounds, with an additional factor
polynomial in $b$ and $K$.
\end{lemma}
\begin{proof}
There are at most $2^b$ sets of each of the first two types per
block. A clause touches at most $K$ blocks, and each such block has
at most $2^q$ assignments. Thus the number of enumerated tuples for
one clause is at most $2^{qK}$; this bound also covers clauses with
several variables in the same block. In fact, if $C$ has $k$ distinct
variables, the tuple count is exactly
$2^{\sum_{i\in I(C)}q_i-k}$: falsifying $C$ fixes one bit per variable
of $C$, and the other bits in the touched blocks are free.
Each clause set contains
$(b-s)|I(C)|$ elements. The other set sizes are $b-s+1$ and $b-s$.
Writing every element with a consecutive binary label gives the
length bound. Lexicographic enumeration, testing the local literals,
and writing each set have the claimed costs.
\end{proof}

For every fixed $b$, substituting~\eqref{eq:source-width} gives
\begin{equation}\label{eq:poly-enumeration}
 2^{qK_N}\le2^qN^{q(1+\eps)},\qquad
 m_H=O_{b,\eps,\lambda}
       \bigl(N^{2+\eps+q(1+\eps)}\bigr).
\end{equation}
The rank is $O_{b,\eps}(\log N)$, and both the encoding length and
construction time are polynomial in $N$, with the dependence on
width given explicitly by~\eqref{eq:number-sets}.

\begin{theorem}[Near-exhaustive hardness of Hitting Set]\label{thm:hit}
Under Assumption~\ref{ass:source}, Hitting Set has no uniform
deterministic $O(2^{(1-\delta)n}B^{O(1)})$-time algorithm for any
fixed $\delta\in(0,1)$. For each such $\delta$, there is already
an image promise family with polynomially many sets and rank
$O_\delta(\log n)$ on which no algorithm with this running-time
guarantee is correct. The constants also depend on the fixed source
parameters.
\end{theorem}
\begin{proof}
Given any fixed $\gamma>0$, choose a fixed $b$ with $b/q\le1+\gamma$
using~\eqref{eq:ratio}. Lemmas~\ref{lem:hit-correct}
and~\ref{lem:hit-cost} give a polynomial-time many-one reduction
with $n\le(1+\gamma)N+b$ and $B=N^{O(1)}$.
Lemma~\ref{lem:transfer} gives the exclusion.
For a specified $\delta$, fix one such $b$ with
$(1-\delta)b/q<1$. The same contradiction applies to an algorithm
correct only on this reduction's image. The size and rank bounds
follow from~\eqref{eq:poly-enumeration} and~\eqref{eq:rank}.
\end{proof}

\section{Set Splitting from Fixed Block Budgets}\label{sec:split}
Every feasible hitting set in Section~\ref{sec:hit} selects exactly
$s$ elements from each block $U_i$. Cygan et al.~\cite[Section~3.3]{cygan}
enumerate possible block occupancies in their reduction to Set Splitting.
Here the encoding fixes all occupancies in advance, so two color anchors
suffice to construct a single instance.

\subsection{Construction and correctness}
Starting from $(U,\calE,t)$ of Section~\ref{sec:hit}, introduce two
new elements $r_*,b_*$ and put $U'=U\cup\{r_*,b_*\}$. Define
\begin{equation}\label{eq:split-family}
 \calE'=
 \{\{r_*,b_*\}\}
 \ \cup\ \{E\cup\{b_*\}:E\in\calE\}
 \ \cup\ \bigcup_{i=1}^g
       \{X\cup\{r_*\}:X\in\tbinom{U_i}{s+1}\}.
\end{equation}
The first set separates the anchors. Name their colors red and
blue respectively. The second type requires each old set to contain
a red element. The third type prevents any block from containing
more than $s$ red elements.

\begin{lemma}[Anchored correspondence]\label{lem:split-correct}
The set system $(U',\calE')$ can be split if and only if
$(U,\calE)$ has a hitting set of size at most $gs$.
With $r_*$ fixed red and $b_*$ fixed blue, valid colorings are in
bijection with the feasible hitting sets.
\end{lemma}
\begin{proof}
Let $H$ be a feasible hitting set. By Lemma~\ref{lem:hit-correct},
$|H\cap U_i|=s$ for all $i$. Color $H$ and $r_*$ red, and
$U\setminus H$ and $b_*$ blue. The anchor pair is split.
Every $E\cup\{b_*\}$ contains a red element of $E\cap H$ and
the blue anchor. Every $(s+1)$-subset $X$ of a block contains a
blue element because that block has only $s$ red elements; thus
$X\cup\{r_*\}$ is also split.

Conversely, take a valid coloring and name the anchor colors as above.
Let $H$ be the red elements in $U$. Splitting $E\cup\{b_*\}$
implies that $H$ hits $E$. If any $U_i$ had at least $s+1$ red
elements, an all-red $(s+1)$-subset $X$ would make
$X\cup\{r_*\}$ monochromatic. Hence $|H\cap U_i|\le s$ for
each $i$, giving $|H|\le gs$. This is a feasible hitting set.
Once the anchors are fixed, $H$ determines every color, which proves
the bijection.
\end{proof}

\begin{example}[Expressing a block budget by colors]
In Example~\ref{ex:block}, each four-element block has budget two.
Adding $X\cup\{r_*\}$ for every triple $X$ prevents three red
elements in that block. Meanwhile, the old occupancy sets are all
triples; after adding $b_*$, they prevent three blue elements.
Thus every valid coloring has exactly two elements of each color
in the block. An old clause set $\{c,d\}$ becomes
$\{c,d,b_*\}$ and requires at least one of $c,d$ to be red.
\end{example}

With the anchor colors fixed, a missed clause set becomes an all-blue
set. Thus the blocking replacement leaves exactly one monochromatic
set in the coloring that encodes the original solution.

\subsection{Parameters and the time consequence}
The exact universe size and bounds on the other parameters are
\begin{align}
 n_S&=bg+2,\label{eq:split-size}\\
 m_S&\le1+m_H+g\binom b{s+1},\label{eq:split-number}\\
 r_S&\le\max\{2,r_H+1,s+2\}.\label{eq:split-rank}
\end{align}
For fixed $b$, the extra number of sets is $O_b(N)$, and the
extra construction time is polynomial. On source inputs the full
output has polynomial encoding length and rank $O_b(\log N)$.

\begin{theorem}[Near-exhaustive hardness of Set Splitting]\label{thm:split}
Under Assumption~\ref{ass:source}, Set Splitting has no uniform
deterministic $O(2^{(1-\delta)n}B^{O(1)})$-time algorithm for any
fixed $\delta\in(0,1)$. For each fixed $\delta$, the exclusion
already holds on a corresponding image family with polynomially
many sets of rank $O_\delta(\log n)$.
\end{theorem}
\begin{proof}
Compose the construction of Section~\ref{sec:hit} with
\eqref{eq:split-family}. Correctness follows from
Lemmas~\ref{lem:hit-correct} and~\ref{lem:split-correct}.
For every fixed $\gamma>0$, choose $b/q\le1+\gamma$ to obtain
$n_S\le(1+\gamma)N+b+2$. Equations~\eqref{eq:poly-enumeration}
and~\eqref{eq:split-number} give polynomial construction time
and length. Apply Lemma~\ref{lem:transfer}; the image-family
refinement follows by fixing $b$ for the proposed saving $\delta$.
\end{proof}

Each unique-SAT mother yields exactly two labeled valid colorings,
exchanged by global color reversal; its unsatisfiable companion yields
none. The two bijections above establish this correspondence.

\section{Set Cover and Binary Integer Feasibility}
\label{sec:extensions}
\subsection{Set Cover parameterized by the number of sets}
Set Cover takes a universe $W$, an indexed family of available sets
$(S_u)_{u\in U}$, and a budget $t$. It asks whether at most $t$ of
these sets cover $W$. Its parameter in this paper is $n=|U|$, the
number of available sets. The family retains one index per source element, including when two indices
represent equal sets. The bijection below counts selections of indices.

Given a Hitting Set instance $(U,\calE,t)$, write
$\calE=(E_1,\ldots,E_m)$ and define
\begin{equation}\label{eq:dual}
 W=\{1,\ldots,m\},\qquad S_u=\{j:u\in E_j\}\quad(u\in U).
\end{equation}
This is the usual incidence duality: a universe element becomes an
available set, and an old constraint becomes an element to be covered.

\begin{proposition}[Duality with the parameter preserved]\label{prop:cover}
A subset $H\subseteq U$ hits every $E_j$ if and only if the indexed
subfamily $(S_u)_{u\in H}$ covers $W$. Its cardinality is $|H|$ in
both interpretations. The dual instance has $|U|$ available sets,
$m$ universe elements, and the same total number of incidences.
If the original rank is at most $r$, every dual element belongs to
at most $r$ available sets.
\end{proposition}
\begin{proof}
An element $j\in W$ is covered by the selected sets exactly when
some selected $u$ belongs to $E_j$. Thus coverage of all $j$ is
identical to hitting every $E_j$. The incidence pairs $(u,j)$ are
unchanged, only their indexing roles are exchanged. In particular,
the frequency of $j$ in the dual system is $|E_j|$.
\end{proof}

\begin{example}[Choices and constraints exchange roles]
Let $U=\{a,b,c\}$, $E_1=\{a,b\}$, and $E_2=\{b,c\}$.
Then $W=\{1,2\}$ and
$S_a=\{1\}$, $S_b=\{1,2\}$, $S_c=\{2\}$.
The one-element hitting set $\{b\}$ corresponds to the one-set
cover consisting of $S_b$. The three possible selection coordinates
remain three: the universe size of the dual is a different quantity.
\end{example}

In the dual instance, the selection that misses one clause set leaves
exactly its corresponding element uncovered. A clause replacement
changes only the coverage requirements indexed by that clause.

\begin{theorem}[Near-exhaustive hardness of Set Cover]\label{thm:cover}
Under Assumption~\ref{ass:source}, Set Cover with $n$ available sets
has no uniform deterministic
$O(2^{(1-\delta)n}B^{O(1)})$-time algorithm for any fixed
$\delta\in(0,1)$. For each such $\delta$, the exclusion already holds
on a corresponding image family with polynomially many universe
elements and maximum element frequency $O_\delta(\log n)$.
\end{theorem}
\begin{proof}
Apply~\eqref{eq:dual} to the image of Section~\ref{sec:hit}.
The number of available sets is exactly $bg$, and the new universe
has $m_H$ elements. Transposing the explicitly listed incidence
relation takes polynomial time and produces polynomial encoding
length. A target algorithm would therefore solve the Hitting Set
image with the same exponent, contradicting Theorem~\ref{thm:hit}.
The frequency bound is the rank bound in Proposition~\ref{prop:cover}.
\end{proof}

\subsection{0--1 integer linear programming without auxiliary variables}
Consider feasibility of an explicitly encoded system
\[
 Ax\ge d,\qquad x\in\{0,1\}^n,
\]
with integral matrix $A$ and right-hand side $d$. The parameter is
its number of binary variables. Each clause becomes one inequality on
the same variables. Clauses are elementary
pseudo-Boolean constraints; see, for example, the constraint
representation in E\'en and S\"orensson~\cite{een}.

For a normalized source clause $C$, let $P(C)$ and $Q(C)$ be the
indices of its positive and negative literals. Replace $C$ by
\begin{equation}\label{eq:ilp}
 \sum_{i\in P(C)}x_i-\sum_{j\in Q(C)}x_j\ge 1-|Q(C)|.
\end{equation}

\begin{proposition}[Clause inequalities]\label{prop:ilp}
For a CNF $F$ on $N$ variables with $M$ clauses of maximum width
$K$, the system~\eqref{eq:ilp} has exactly $N$ binary variables
and $M$ inequalities. Its feasible binary vectors are precisely
the satisfying assignments of $F$. All coefficients lie in
$\{-1,0,1\}$, each row has at most $K$ nonzero entries, and every
right-hand side has absolute value at most $K+1$.
\end{proposition}
\begin{proof}
For a binary vector, the number of true literals in $C$ is
\[
 \sum_{i\in P(C)}x_i+\sum_{j\in Q(C)}(1-x_j).
\]
The clause is satisfied exactly when this number is at least one.
Rearranging gives~\eqref{eq:ilp}. Applying the equivalence to every
clause proves the solution correspondence and all parameter bounds.
Sparse row encoding takes polynomial time and space; a dense
matrix encoding is polynomial as well.
\end{proof}

\begin{example}[Signed coefficients retain the same choices]
The clause $(x_1\vee\neg x_2\vee x_3)$ becomes
$x_1-x_2+x_3\ge0$. Its sole falsifying assignment on these
coordinates, $(0,1,0)$, violates the inequality; every other binary
assignment satisfies it.
\end{example}

A blocking replacement changes a single row of the system.
The original solution violates that row and satisfies every other row.

\begin{theorem}[Near-exhaustive hardness of binary integer feasibility]
\label{thm:ilp}
Under Assumption~\ref{ass:source}, 0--1 integer linear programming
feasibility on $n$ variables has no uniform deterministic
$O(2^{(1-\delta)n}B^{O(1)})$-time algorithm for any fixed
$\delta\in(0,1)$. This holds even with coefficients in
$\{-1,0,1\}$, $O(\log n)$ nonzeros per row, right-hand sides of
absolute value $O(\log n)$, and $\Theta(n^{2+\eps})$ inequalities
for the fixed source parameter $\eps$.
\end{theorem}
\begin{proof}
Proposition~\ref{prop:ilp} maps a source input to an equivalent
system with $n=N$, $M_N$ rows, and polynomial encoded length.
The stated restrictions follow from~\eqref{eq:source-width} and
\eqref{eq:source-density}. An algorithm with the stated running time would decide the
source in $2^{(1-\delta)N}N^{O(1)}$ time, contradicting
Assumption~\ref{ass:source}.
\end{proof}

In particular, a uniquely satisfiable mother has exactly one feasible
binary vector in this representation, and its companion has none.
The lower bound therefore also applies to the corresponding
zero-or-one-feasible-vector promise image.

\subsection{Hypergraph Independent Set as a complement corollary}
For a hypergraph $(U,\calE)$, an independent set is a subset
$I\subseteq U$ that contains no entire hyperedge. The decision
problem asks whether $|I|\ge k$ is possible. This is the usual
hypergraph independent-set convention, with $n=|U|$ as parameter.

For every $E\in\calE$,
\[
 E\nsubseteq I\quad\Longleftrightarrow\quad E\cap(U\setminus I)\ne\varnothing.
\]
Thus $I$ is independent with $|I|\ge n-t$ if and only if
$U\setminus I$ is a hitting set of size at most $t$.
Keep the hypergraph unchanged and replace the budget by $n-t$.
If the original selection misses exactly one indexed edge, its
complement contains that edge and no other.

\begin{corollary}[Hypergraph Independent Set]\label{cor:independent}
Under Assumption~\ref{ass:source}, Hypergraph Independent Set has
no uniform deterministic $O(2^{(1-\delta)n}B^{O(1)})$-time algorithm
for any fixed $\delta\in(0,1)$. For each $\delta$, this already
holds on a corresponding polynomial-size image family of rank
$O_\delta(\log n)$.
\end{corollary}
\begin{proof}
Complementation preserves the number of vertices, rank, and incidence size,
so Theorem~\ref{thm:hit} applies.
\end{proof}

For fixed $b$, the resulting hypergraphs have logarithmic rank. Hypergraph Vertex
Cover is Hitting Set, and hypergraph two-colorability is Set Splitting.

\section{Relative Incompleteness and Optimal Exponential Rates}\label{sec:relative}
Fix a reduction $R$ and its encoding parameters. In the semantic context
system of Luo and Xu~\cite[Definitions~2.1 and~2.4]{luo-xu}, take the
realizations to be the indexed target instances in the image of the source
promise. Let $P(X)=1$ if $X$ is feasible and $P(X)=0$ otherwise.
An observation $I$ records the public layout (coordinate and constraint
indices and any cardinality bound), the positions queried, and their
contents. Its realization set $\mathcal C(I)$ consists of the images
consistent with that record. Relative incompleteness for $P$ means
precisely that $P(\mathcal C(I))=\{0,1\}$.

A query reads one NAE constraint, one integer row including its
right-hand side, one set to hit or split, or one hyperedge. In Set
Cover it reads the indices of all available sets covering one specified
universe element. Use the indexed version of the constructions:
retain repeated constraints, list the fixed constraints in a fixed
order, and list the constraints arising from each source clause
consecutively in source order. Within a clause group, order the
generating tuples lexicographically. These conventions preserve feasibility
and the parameter bounds.

\begin{theorem}[Relative incompleteness and query lower bounds]\label{thm:relative}
Let $F$ be a uniquely satisfiable mother with $r\ge1$ distinct positions
at which a legal single-clause replacement yields an unsatisfiable
companion. For each of the six reductions and every observation $I$
of fewer than $r$ indexed constraints of $R(F)$, there is a legal
companion $F_j^{-}$ with $R(F_j^{-})\in\mathcal C(I)$. Consequently
$I$ is incomplete relative to feasibility. The conclusion also holds
for the transcript of any deterministic adaptive observer making
fewer than $r$ such queries on $R(F)$.
\end{theorem}
\begin{proof}
For each source position $j$, let $B_j$ be the group of target
constraints contributed by its clause $C_j$. The groups have disjoint
indices. In NAE-SAT and integer feasibility, $B_j$ consists of one
constraint. In Hitting Set, write $k_{ij}$ for the number of variables
of $C_j$ in block $V_i$. By~\eqref{eq:clause-set}, the group size is
\[
 |B_j|=\prod_{i\in I(C_j)}2^{|V_i|-k_{ij}}.
\]
Indeed, a falsifying tuple fixes the values of exactly $k_{ij}$
variables in each touched block and can choose all other values freely.
A legal replacement changes signs on the same support. The group size
and hence every group boundary stay fixed. All groups other than $B_j$
retain their contents, as do the occupancy and code-validity sets.

Hypergraph Independent Set retains these indexed edges. Set Splitting
appends the same blue anchor to each old edge and adds constraints
independent of clause signs. In Set Cover the list read at a universe
element is precisely its indexed Hitting Set edge by~\eqref{eq:dual}.
Thus in each representation the public layout is the same for $F$ and
$F_j^{-}$, and all changes are confined to $B_j$.

Fewer than $r$ queries leave at least one of the $r$ eligible groups
untouched. Choose its index $j$. The observed records coincide, while
correctness of $R$ gives $P(R(F))=1$ and $P(R(F_j^{-}))=0$. These
two realizations witness the required semantic separation. For adaptive
queries, choose $j$ from the groups missed on the run on $R(F)$.
Induction on the transcript gives the same next query and answer on
$R(F_j^{-})$ at every step.
\end{proof}

\paragraph{When are the observations sufficient?}
Fix a feasible image $X=R(F)$. For each infeasible image $Y$ with
the same public layout, let $\Delta(X,Y)$ be the set of indexed
constraint positions where $X$ and $Y$ differ. The record of $X$ on
positions $S$ determines feasibility on the full image family exactly
when $S$ meets every such $\Delta(X,Y)$: an infeasible image agrees
with the record precisely when its difference set misses $S$.
Thus the minimum size of a sufficient observation is the minimum size
of a hitting set for these difference sets. This is the target-side
form of the criterion in Luo and Xu~\cite[Theorem~4.6]{luo-xu}.

Suppose $F$ has exactly $r$ legal blocking positions. If the comparison
is restricted to $X$ and the images obtained by replacing one clause
of this same $F$ at each such position $j$, the minimum is exactly $r$.
Indeed, each $\Delta(X,R(F_j^-))$ is nonempty by opposite feasibility
and lies in its own group $B_j$. A sufficient observation must meet all
$r$ disjoint difference sets, and one position from each suffices.
On the full image family these companions give the lower bound in
Theorem~\ref{thm:relative}; sufficiency requires meeting the difference
sets of all infeasible images with the same layout. The distinction
already arises for fixed-support SAT in~\cite[Example~4.8]{luo-xu}:
the only redundant position of $(x)\land(y)\land(x\lor y)$ is the
third, yet $(\neg x)\land(\neg y)\land(x\lor y)$ agrees there and
is unsatisfiable. A sufficient observation in that example must also
include at least one of the two unit clauses.

\paragraph{Violation counts on the full assignment space.}
Use the indexed groups $B_j$ above, with all remaining constraints in
$B_{\mathrm{enc}}$. For NAE-SAT take the reference bit to be zero. For Set Splitting
fix $r_*$ red and $b_*$ blue. In Set Cover each universe element
contributes one coverage requirement.

\begin{theorem}[Preservation of violation counts]\label{thm:violations}
For each of the six reductions, the assignment map $E$ is a
solution-space encoding in the sense of Definition~\ref{def:encoding}.
For every assignment $a$ and every clause position $j$,
\begin{equation}\label{eq:group-violation}
 \viol_{B_j}(E(a))=\mathbf{1}\{a\not\models C_j\}.
\end{equation}
Consequently,
\[
 \viol_{R(F)}(E(a))=\viol_F(a)
 \qquad\text{for every }a\in\{0,1\}^N.
\]
\end{theorem}
\begin{proof}
In NAE-SAT the assignment $E(a)=(a,0)$ violates a constraint exactly
when all its original literals are false. In binary integer feasibility
$E(a)=a$, and adding $|Q(C)|$ to both sides of~\eqref{eq:ilp}
expresses the requirement that at least one literal be true.
In both cases $B_{\mathrm{enc}}$ is empty and each $B_j$ is a singleton.

For Hitting Set the occupancy sets and the budget force exactly $s$
selections in each block. The code-validity sets then leave precisely
the codewords, giving the bijection $a\mapsto H(a)$ before any clause
sets are imposed. By~\eqref{eq:equal-size}, $H(a)$ misses the set
generated by a tuple $(u_i)_{i\in I(C_j)}$ exactly when
\[
 u_i=a|_{V_i}\qquad\text{for every }i\in I(C_j).
\]
There is only one tuple with these restrictions. It is enumerated
in~\eqref{eq:clause-set} exactly when $a$ falsifies $C_j$.

In Set Splitting the anchor and block constraints force the red
elements of $U$ to form a codeword in each block. An augmented clause
set is monochromatic precisely when it is all blue, that is, when
$H(a)$ misses the original set. In Set Cover the selection indexed by
$H(a)$ leaves an element uncovered exactly when the corresponding set
is missed. In Hypergraph Independent Set the complement $U\setminus H(a)$
contains precisely the missed edges. These correspondences are
reversible on the block constraints alone and preserve the applicable
budgets. They therefore give the required bijections and preserve
each violation separately. Summing~\eqref{eq:group-violation} over $j$
gives the total count since $E(a)$ satisfies $B_{\mathrm{enc}}$.
\end{proof}

\begin{corollary}[Blocking the unique solution]\label{cor:single-constraint}
Suppose $F$ and $F\setminus\{C_j\}$ have the same unique solution
$a^\star$. Replace $C_j$ on the same variables by the clause falsified
by $a^\star$, obtaining $F^-$. In each reduction $E(a^\star)$ violates
exactly one constraint of $R(F^-)$. Deleting this constraint restores
$E(a^\star)$ as the unique feasible candidate under the stated
normalizations and the original cardinality bounds.
\end{corollary}
\begin{proof}
The replacement leaves $E$, $B_{\mathrm{enc}}$, and all groups other than $B_j$
unchanged. By Theorem~\ref{thm:violations} the sole violation belongs
to the new $B_j$. After its deletion $E(a^\star)$ is feasible.
Any feasible candidate still satisfies $B_{\mathrm{enc}}$ and hence encodes an
assignment satisfying every $C_i$ with $i\ne j$. By uniqueness this
assignment is $a^\star$.
\end{proof}

A single clause replacement may change many target constraints.
Yet the encoded solution of the mother violates exactly one of them,
regardless of how many constraints encode the clause.

The six reductions realize the finite diagonal argument of Luo and
Xu~\cite[Sec.~6.3]{luo-xu} through solution-dependent blocking.
The mother's own solution determines the blocking clause. In Hitting
Set, for example, the corresponding constraint is the one set in the
companion that the mother's unique hitting set misses.
Corollary~\ref{cor:single-constraint} identifies the same mechanism
in all six representations. Whenever an observation of the mother
leaves a legal blocking group unread, a sound evaluator cannot accept
on that record, since the companion gives the same record. Yet the
mother is feasible, so the evaluator cannot reject either.
We therefore call the images of SRK mothers and their legal companions
\emph{self-referential instances} of the respective target problems.

\paragraph{Algorithm transfer among seven self-referential instance families.}
Let $R_0(F)=F$ and let $R_1,\ldots,R_6$ denote the six reductions in
Table~\ref{tab:summary}. Use the indexed encodings of this section
with the source variable count $N$ and the common clause width $K_N$
in the public layout.

\begin{proposition}\label{prop:image-transfer}
Fix the encoding parameters. For every $i,j\in\{0,\ldots,6\}$, a
polynomial-time map sends $R_i(F)$ to $R_j(F)$ for every source
promise instance $F$. If feasibility on any one of the seven families
can be decided in time $T(N)$, then feasibility on each of the other
six can be decided in time $T(N)+N^{O(1)}$.
\end{proposition}
\begin{proof}
We construct decoders $D_i$ with $D_i(R_i(F))=F$. Take $D_0$ to be
the identity. In Hitting Set, $N$ and the
block parameter determine the blocks, codebooks, and fixed prefix of
occupancy and code-validity sets. The first set in each subsequent
clause group meets exactly the blocks $I$ touched by that clause,
since each block complement is nonempty. The group has
$2^{\sum_{i\in I}|V_i|-K_N}$ entries: falsifying the clause fixes
exactly $K_N$ variables. This determines where the next group starts,
including when sets occur more than once. For each entry $E$, the
complement $U_i\setminus E$ decodes to a block assignment for every
$i\in I$. Over the whole group these tuples exhaust the falsifying
assignments on the touched blocks. The coordinates constant across
all tuples are exactly the clause variables; a constant zero gives a
positive literal and a constant one a negative literal.

In NAE-SAT delete the shared variable from each constraint. In binary
integer feasibility read the literal signs from the nonzero row
coefficients. The other encodings recover the indexed Hitting Set
edges directly. In Set Splitting take the sets containing $b_*$ and
not $r_*$ and remove $b_*$ from each. In Set Cover transpose the
indexed incidence relation. In Hypergraph Independent Set read the
edge list itself. Each decoder recovers the source clauses in order
in polynomial time. Thus $R_j\circ D_i$ sends each mother and each
of its companions to their respective representations in family $j$.
Both stages take $N^{O(1)}$ time. Choosing $j$ to be the family with
the given algorithm proves the time bound.
\end{proof}
In particular, a bound $O^*(2^{(1-\delta)N})$ on any one family
transfers with the same $\delta$ to all seven. For a bound expressed
instead in the target parameter $n_i$, a fixed saving carries over
whenever $(1-\delta)n_i\le (1-\eta)N+O(1)$ for some fixed $\eta>0$.

Choosing blocks of logarithmic size keeps the number of extra selection
coordinates sublinear and allows quasipolynomial-time conversions.

\begin{corollary}[Equality of the optimal exponential rates]\label{cor:rates}
Set $b=\max\{4,\lceil\log_2 N\rceil\}$ in the block encodings.
Let $n_0=N$ and let $n_i$ be the parameter of $R_i(F)$ in
Table~\ref{tab:summary} for $1\le i\le 6$. For each $i$, let
$\sigma_i$ be the infimum of all $c\ge 0$ for which a uniform
deterministic algorithm decides feasibility on family $i$ in
worst-case time $2^{c n_i+o(n_i)}$, including input processing.
Then $n_i=N+O(N\log\log N/\log N)$ for every $i$, and the seven
families are mutually reducible in time $2^{O((\log N)^2)}$. In particular,
\[
 \sigma_0=\sigma_1=\cdots=\sigma_6.
\]
\end{corollary}
\begin{proof}
Stirling's formula gives $q=b-\tfrac12\log_2 b+O(1)$. Thus the
number of elements in the Hitting Set encoding is
\[
 b\left\lceil N/q\right\rceil
 =N+\frac{N\log_2\log_2 N}{2\log_2 N}
   +O\!\left(\frac{N}{\log N}\right).
\]
Table~\ref{tab:summary} gives the other parameter bounds.
Since $2^b=O(N)$, the block codebooks and all block constraints,
including the extra sets in~\eqref{eq:split-family}, take polynomial
time to enumerate. Each clause touches at most $K_N$ blocks.
As $q,K_N=O(\log N)$ and $M_N=N^{O(1)}$, the enumeration bound
in~\eqref{eq:number-sets} gives
\[
 2g2^b+M_N2^{qK_N}=2^{O((\log N)^2)}.
\]
All six encodings therefore have length at most $2^{O((\log N)^2)}$.
Writing the incidence lists, transposing them for Set Cover, and
decoding the indexed groups as in Proposition~\ref{prop:image-transfer}
take time polynomial in $N$ and the enumeration bound.

For any admissible rate $c$ on family $j$, converting from family $i$
by $R_j\circ D_i$ and running the algorithm takes time
\[
 2^{O((\log N)^2)}+2^{c n_j+o(n_j)}=2^{c n_i+o(n_i)},
\]
since $(\log N)^2=o(N)$ and $n_i,n_j=N+o(N)$. Taking infima gives $\sigma_i\le\sigma_j$,
and exchanging $i$ and $j$ gives equality.
\end{proof}

\begin{corollary}[The common exponential rate under \SRK]\label{cor:common-rate}
Under Assumption~\ref{ass:source},
\[
  \sigma_0=\sigma_1=\cdots=\sigma_6=1.
\]
\end{corollary}
\begin{proof}
By Corollary~\ref{cor:rates}, it suffices to determine $\sigma_0$.
Exhaustive search gives
$\sigma_0\le 1$. Any admissible $c<1$ for the source would give a
fixed saving of $(1-c)/2$ in the exponent for all sufficiently large
$N$, contradicting \SRK.
\end{proof}

\section{Discussion}\label{sec:discussion}

\subsection{Hardness Transfer in NP-Completeness Theory and in This Work}
\label{sec:transfer-comparison}

Consider a uniquely satisfiable mother formula $F$ and an unsatisfiable
companion $F^-$. What must a reduction preserve about this pair?
In a standard proof of NP-hardness by polynomial-time many-one
reduction from SAT, correctness requires that $R(F)$ be feasible and
$R(F^-)$ infeasible. The proof need not explain how changing one
clause of $F$ reverses the answer in the target. Once the reduction
works for all SAT instances, a polynomial-time algorithm for the target
would give one for SAT and hence for every problem in NP~\cite{cook,karp}.

Our reductions also preserve the effect of the change on individual
candidates. For every assignment, each falsified clause contributes
exactly one violation in its own group of target constraints
(Theorem~\ref{thm:violations}). In particular, the encoding of the unique
solution of $F$ violates exactly one constraint of $R(F^-)$. Deleting
that constraint restores the encoded solution and its uniqueness
under the prescribed normalizations and cardinality bounds
(Corollary~\ref{cor:single-constraint}).

The relation between a mother and \emph{all} its companions explains
why local observations can leave feasibility undetermined. If $F$ has
$r$ legal blocking positions, observing fewer than $r$ indexed
constraints of $R(F)$ leaves at least one corresponding group
unobserved. Blocking at that position reverses feasibility without
changing anything observed (Theorem~\ref{thm:relative}). Thus the same
logical obstruction survives whether the candidate is a truth
assignment, a collection of sets, or a binary vector.

Transferring a time bound requires a separate argument. A polynomial-time
reduction may increase the input length polynomially without affecting
polynomial-time solvability. Yet doubling the search parameter can
erase a fixed saving in the exponent. For Set Cover, for example, enumerating subfamilies
makes the number of available sets the relevant parameter. With
logarithmic blocks, all six parameters in Table~\ref{tab:summary}
are $N+o(N)$. The reductions and their inverses on the canonical
images take quasipolynomial time, so the seven families have the same
optimal exponential rate (Corollary~\ref{cor:rates}). The logical
obstruction and the equality of rates hold unconditionally.
Under \SRK, the common rate is $1$.

We can now answer the question raised in the introduction in the
affirmative. In NP-completeness theory, hardness can be transferred
without identifying its source. Our reductions show that one can go
further and preserve both the logical mechanism behind hardness and
its computational consequences.

These two aspects of hardness transfer correspond to \emph{structure
preservation} and \emph{scale preservation}, respectively. The key to
structure preservation is that a legal clause replacement changes only
its own group of constraints and leaves all group boundaries fixed.
This preserves relative incompleteness under indexed local observations
and transfers the corresponding unconditional query lower bound.
For scale preservation, logarithmic blocks give a search space of size
$2^{N+o(N)}$ at a construction cost of $2^{o(N)}$. \emph{In short,
structure preservation addresses why a problem is hard, while scale
preservation addresses how hard it is.}

The same bounds on search space and construction time apply to any
explicitly encoded CNF family with
$M\le N^a$ and $K\le d\log_2 N$ for fixed $a,d>0$. A near-exhaustive
hardness assumption for such a family would give the same time
exclusions. The general CNF-SAT hypothesis alone does not specify
where hard instances occur (Proposition~\ref{prop:cnf-implication}).

In the set-system reductions, the block size determines the trade-off
between the number of elements and the number of constraints. Larger
blocks bring $b/q$ closer to one, but a clause with one variable in
each of $K$ distinct full blocks generates $2^{(q-1)K}$ sets. For any
fixed $\gamma>0$, we can choose a constant block size that gives at
most $(1+\gamma)N+O(1)$ elements and polynomially many constraints.
Logarithmic blocks reduce the element count to $N+o(N)$, with a
quasipolynomial upper bound on the number of constraints. This raises
a question about the efficiency of solution-space encoding.
\emph{Can one encode the source instance using $N+o(N)$ elements and
polynomially many constraints while preserving solution-dependent
blocking and relative incompleteness?}

\subsection{Algorithmic Advances and Self-Referential Instances}
\label{sec:algorithmic-advances}

Recent SAT algorithms also cover growing clause widths.
The uniform bound of Claude~\cite[Theorem~1]{claude} gives subexponential
exact counting for $K=o((\log N)^{1/4}/\sqrt{\log\log N})$.
Chen, Mao, and Zhang~\cite[Appendix~A]{cmz} combine disjoint sparsification
with the algorithm of OpenAI~\cite{openai-eth} to reach
$K=o((\log N/\log\log N)^{1/3})$ at arbitrary density.
They also obtain subexponential time at arbitrary width for $M=O(N)$.
Our source has $K=\lceil(1+\eps)\log_2 N\rceil$ and
$M=\Theta(N^{2+\eps})$, outside both regimes.
The same SAT algorithms apply to NAE-SAT and Set Splitting. Each NAE
constraint is equivalent to two clauses of the same width on the same
variables, and Set Splitting is the positive-literal case of NAE-SAT.
Our NAE constraints have width $K+1$, and our Set Splitting instances
have rank $\Theta(\log n)$ for fixed block size.

Between subexponential time and exhaustive search lies a range of
exponential running times. Dantsin and Wolpert~\cite{dw} give a
deterministic CNF-SAT algorithm running in
$O^*(2^{N(1-1/\log_2(2M))})$ time. For our source family,
$\log_2(2M)=(2+\eps)\log_2 N+O(1)$, so the bound becomes
$O^*(2^{N-\Theta(N/\log N)})$. The speedup over exhaustive search
is superpolynomial, but the fraction saved in the exponent tends to
zero. \SRK\ allows such improvements and rules out any fixed positive
fractional saving. This raises the following question.
\emph{Are there natural regimes of clause width and
density in which the optimal exponential rate lies strictly between
zero and one?}

Why might the optimal exponential rate reach one at logarithmic width
and high density? The geometry of the solution space provides some insight.
At logarithmic width, typical solutions become isolated well before the
solution count falls to order one. Zhao~\cite{zhao} shows that over
a range of densities below the satisfiability threshold, exponentially
many solutions remain, yet almost every solution has no other solution
within a linear Hamming radius. Each random clause excludes a fraction
$2^{-K}$ of all assignments. Thus, for the expected solution count
$2^N(1-2^{-K})^M$ to converge to a positive constant, the number of
clauses must satisfy $M=\Theta(N^{2+\eps})$, as in~\eqref{eq:source-density}.
In the critical window, distinct surviving solutions are typically
separated by a Hamming distance of $(1/2+o(1))N$~\cite{zhao}.
The Poisson limit of Fang et al.~\cite{fang} gives positive limiting
probabilities for both zero and one solution. When a unique solution
remains, it determines how to replace a redundant clause on the same
variables to block that solution.

Kundu et al.~\cite[Theorem~6.6]{kundu} show that a subexponential
algorithm for 3SAT yields a deterministic $2^{o(t)}|I|^{O(1)}$-time
algorithm for $d$-Hitting Set on input $I$ with budget $t$, for every
fixed $d\ge 2$. In our construction, $t=gs=\Theta(n)$, but the rank
grows with $n$. By~\eqref{eq:clause-set}, each set encoding a clause
$C$ has size $(b-s)|I(C)|$. Since $\lceil K/q\rceil\le |I(C)|\le K$,
this size is $\Theta(\log n)$ for fixed block size. Taking complements
of hitting sets gives independent sets in the same hypergraph, so
the rank restriction applies equally to Hypergraph Independent Set.

Recent Set Cover algorithms~\cite{cmz,kkn} measure the exponent in
the universe size $|W|$ and restrict the size of each available set.
In our fixed-block indexed construction, every source clause contributes at least
one element to $W$, and each element belongs to at least one of the
$n=\Theta(N)$ available sets. Counting incidences gives
\[
 \max_{u\in U}|S_u|\ge \frac{|W|}{n}\ge\frac{M}{n}
 =\Omega(N^{1+\eps}).
\]
Thus the largest set grows faster than $\log |W|$, even though each
element belongs to only $O(\log N)$ sets. The cited bounds thus fail to give a fixed saving in the source exponent.

For 0--1 integer programming, Impagliazzo et al.~\cite[Theorem~1.1]{ilps}
obtain a fixed saving in the exponent for systems of $cn$ inequalities
in $n$ variables for any fixed $c>0$. Our reduction produces
$\Theta(n^{2+\eps})$ inequalities, each with only $O(\log n)$ nonzero
coefficients, all equal to $1$ or $-1$. Under \SRK, deciding feasibility
for systems of this form requires near-exhaustive time in the worst case.

\section{Conclusion}\label{sec:conclusion}
Fang et al.~\cite{fang} identified a logarithmic-width random $K$-SAT
regime in which uniquely satisfiable and unsatisfiable formulas both
occur with positive limiting probabilities. They showed how replacing
a redundant clause can block the unique solution and proposed the
self-referential $K$-SAT exhaustive-search hypothesis (\SRK).
Solution independence~\cite{zhou-independence} helps explain how such
self-referential instances arise.
Luo and Xu~\cite{luo-xu} established a logical basis for this hypothesis
through relative incompleteness. Through structure-preserving and
scale-preserving reductions, the present paper shows how the logical
mechanism behind hardness and its conjectured computational consequences
carry over to six other problems. The seven self-referential instance
families share the same logical obstruction and have the same optimal
exponential rate, each measured in its own natural parameter. Both
results hold independently of \SRK. Under \SRK, the common rate is $1$.
Taken together, these results support the view that
\emph{computational hardness is fundamentally logical}
(cf.~\cite{fagin,immerman,vardi,ad}). In the spirit of Fang et al.~\cite[Sec.~7.3]{fang},
the hardness of these self-referential families may be understood as
a projection of G\"odelian incompleteness onto finite computation.

\emph{Beyond this qualitative understanding, computational hardness
can also be studied quantitatively in terms of information.}
Fang et al.~\cite[Theorem~9]{fang} established unconditional lower bounds
on the number of clause queries required to distinguish a mother formula
from its companions. Theorem~\ref{thm:relative} extends the deterministic
bound to all six target families. If the mother has $r$ legal blocking
positions, any correct deterministic observer must query at least $r$
indexed constraints on its image, even when choosing them adaptively.
The static--dynamic
obstacle~\cite[pp.~21--22]{fang}, however, makes it unlikely that
such information lower bounds alone can yield unconditional time lower
bounds beyond the cost of reading the input for unrestricted algorithms. This obstacle can be seen as one aspect of a deeper gap between
mathematics and physics, namely, the gap between the static structure
of a mathematical problem and the dynamics of its computational
realization. Knowing how much information an algorithm must acquire
leaves open how efficiently it can combine and reuse that information.
Nevertheless, our reductions establish that the seven self-referential
families have the same optimal exponential rate, even though its value
remains unknown. Specific algorithms for these problems, however, may
differ substantially in how they acquire, combine, and reuse information.
While it may be difficult to analyze these processes for all algorithms,
one can study them for a particular algorithm or class of algorithms.
Under what structural conditions do these processes require
near-exhaustive time? Can such conditions be preserved under reductions
so that the resulting time lower bounds carry over to corresponding
algorithms for other problems?


\begingroup\small
\begin{thebibliography}{CDL$^{+}$16}
\bibitem[AD08]{ad}
A. Atserias and V. Dalmau.
\newblock A combinatorial characterization of resolution width.
\newblock \emph{Journal of Computer and System Sciences}, 74(3):323--334, 2008.
\newblock \url{https://doi.org/10.1016/j.jcss.2007.06.025}.

\bibitem[CMZ26]{cmz}
L. Chen, Y. Mao, and G. Zhang.
\newblock Refuting the Set Cover Conjecture via Decision Sparsification.
\newblock arXiv:2612.05587v1, 2026.
\newblock \url{https://arxiv.org/abs/2612.05587v1}.

\bibitem[Cla26]{claude}
Claude (Anthropic).
\newblock A $2^{o(n)}$ Time Algorithm for 3-SAT.
\newblock Manuscript, October 26, 2026.
\newblock \url{https://hexagonmath.org/pdf/2610.00577}.

\bibitem[Coo71]{cook}
S. A. Cook.
\newblock The complexity of theorem-proving procedures.
\newblock In \emph{Proceedings of the Third Annual ACM Symposium on
Theory of Computing}, pages 151--158, 1971.
\newblock \url{https://doi.org/10.1145/800157.805047}.

\bibitem[CDL$^{+}$16]{cygan}
M. Cygan, H. Dell, D. Lokshtanov, D. Marx, J. Nederlof,
Y. Okamoto, R. Paturi, S. Saurabh, and M. Wahlstr\"om.
\newblock On problems as hard as CNF-SAT.
\newblock \emph{ACM Transactions on Algorithms}, 12(3),
Article 41, 41:1--41:24, 2016.
\newblock \url{https://doi.org/10.1145/2925416}.
Full preprint: \url{https://arxiv.org/abs/1112.2275v3}.

\bibitem[DW05]{dw}
E. Dantsin and A. Wolpert.
\newblock Derandomization of Schuler's Algorithm for SAT.
\newblock In \emph{Theory and Applications of Satisfiability Testing
(SAT 2004), Revised Selected Papers}, volume 3542 of Lecture Notes in
Computer Science, pages 80--88. Springer, 2005.
\newblock \url{https://doi.org/10.1007/11527695_7}.

\bibitem[ES06]{een}
N. E\'en and N. S\"orensson.
\newblock Translating pseudo-Boolean constraints into SAT.
\newblock \emph{Journal on Satisfiability, Boolean Modeling and Computation},
2(1--4):1--26, 2006.
\newblock \url{https://doi.org/10.3233/SAT190014}.

\bibitem[Fag74]{fagin}
R. Fagin.
\newblock Generalized first-order spectra and polynomial-time recognizable sets.
\newblock In R. M. Karp, editor, \emph{Complexity of Computation},
volume 7 of \emph{SIAM--AMS Proceedings}, pages 43--73, 1974.

\bibitem[FLL$^{+}$26]{fang}
W. Fang, X. Li, J. Liu, J. Luo, Y. Tong, and K. Xu.
\newblock Self-Referential $K$-SAT and the Finite Analogue of
G\"odel's Incompleteness Theorem.
\newblock arXiv:2607.01671v3, October 29, 2026.
\newblock \url{https://arxiv.org/abs/2607.01671v3}.


\bibitem[Imm82]{immerman}
N. Immerman.
\newblock Relational queries computable in polynomial time.
\newblock In \emph{Proceedings of the Fourteenth Annual ACM Symposium on
Theory of Computing}, pages 147--152, 1982.
\newblock \url{https://doi.org/10.1145/800070.802187}.

\bibitem[ILP$^{+}$14]{ilps}
R. Impagliazzo, S. Lovett, R. Paturi, and S. Schneider.
\newblock 0--1 Integer Linear Programming with a Linear Number of Constraints.
\newblock Electronic Colloquium on Computational Complexity, Report TR14-024, 2014.
\newblock \url{https://arxiv.org/abs/1401.5512}.

\bibitem[IP01]{ip}
R. Impagliazzo and R. Paturi.
\newblock On the complexity of $k$-SAT.
\newblock \emph{Journal of Computer and System Sciences},
62(2):367--375, 2001.
\newblock \url{https://doi.org/10.1006/jcss.2000.1727}.

\bibitem[IPZ01]{ipz}
R. Impagliazzo, R. Paturi, and F. Zane.
\newblock Which problems have strongly exponential complexity?
\newblock \emph{Journal of Computer and System Sciences},
63(4):512--530, 2001.
\newblock \url{https://doi.org/10.1006/jcss.2001.1774}.

\bibitem[Kar72]{karp}
R. M. Karp.
\newblock Reducibility among combinatorial problems.
\newblock In R. E. Miller and J. W. Thatcher, editors,
\emph{Complexity of Computer Computations}, pages 85--103.
Plenum Press, 1972.
\newblock \url{https://doi.org/10.1007/978-1-4684-2001-2_9}.

\bibitem[KKN26]{kkn}
T. Koana, S. Kumabe, and J. Nederlof.
\newblock Subexponential-Time Algorithms for $k$-Set Cover and
Hamiltonicity via Containers.
\newblock arXiv:2612.05927v1, 2026.
\newblock \url{https://arxiv.org/abs/2612.05927v1}.

\bibitem[KPS$^{+}$26]{kundu}
M. Kundu, F. Panolan, S. Saurabh, J. Xue, and M. Zehavi.
\newblock After ETH: Foundations of Subexponential Parameterized Algorithms.
\newblock arXiv:2612.03668, 2026.
\newblock \url{https://arxiv.org/abs/2612.03668}.

\bibitem[Lev73]{levin}
L. A. Levin.
\newblock Universal sequential search problems.
\newblock \emph{Problems of Information Transmission}, 9(3):265--266, 1973.
\newblock \url{https://www.mathnet.ru/eng/ppi914}.

\bibitem[LLT$^{+}$14]{LuLTLX14}
M. Lu, T. Liu, W. Tong, G. Lin, and K. Xu.
\newblock Set Cover, Set Packing and Hitting Set for Tree Convex
and Tree-Like Set Systems.
\newblock In \emph{Theory and Applications of Models of Computation
(TAMC 2014)}, volume 8402 of Lecture Notes in Computer Science,
pages 248--258. Springer, 2014.
\newblock \url{https://doi.org/10.1007/978-3-319-06089-7_17}.

\bibitem[LX26]{luo-xu}
J. Luo and K. Xu.
\newblock Self-Reference and Relative Incompleteness: From Logical
Obstructions to Hardness Hypotheses.
\newblock arXiv:2611.32095v1, 2026.
\newblock \url{https://arxiv.org/abs/2611.32095v1}.

\bibitem[OAI26]{openai-eth}
OpenAI.
\newblock The Exponential Time Hypothesis is False.
\newblock OpenAI Math Release preprint, October 25, 2026.
\newblock \url{https://github.com/openai/math/blob/main/preprints/The-Exponential-Time-Hypothesis-is-False-October-25-2026/paper.pdf}.

\bibitem[Sch78]{schaefer}
T. J. Schaefer.
\newblock The complexity of satisfiability problems.
\newblock In \emph{Proceedings of the Tenth Annual ACM Symposium
on Theory of Computing}, pages 216--226, 1978.
\newblock \url{https://doi.org/10.1145/800133.804350}.


\bibitem[Var82]{vardi}
M. Y. Vardi.
\newblock The complexity of relational query languages.
\newblock In \emph{Proceedings of the Fourteenth Annual ACM Symposium on
Theory of Computing}, pages 137--146, 1982.
\newblock \url{https://doi.org/10.1145/800070.802186}.

\bibitem[VW15]{vw}
V. Vassilevska Williams.
\newblock Hardness of easy problems: Basing hardness on popular
conjectures such as the Strong Exponential Time Hypothesis.
\newblock In \emph{10th International Symposium on Parameterized
and Exact Computation}, volume 43 of LIPIcs, pages 17--29, 2015.
\newblock \url{https://doi.org/10.4230/LIPIcs.IPEC.2015.17}.
\bibitem[XZ25]{xu}
K. Xu and G. Zhou.
\newblock SAT requires exhaustive search.
\newblock \emph{Frontiers of Computer Science}, 19:1912405, 2025.
\newblock \url{https://doi.org/10.1007/s11704-025-50231-4}.

\bibitem[Zha26]{zhao}
C. Zhao.
\newblock Solution-Space Geometry of Logarithmic-Width $K$-SAT and Self-Referential Hardness.
\newblock arXiv:2611.35985, 2026.
\newblock \url{https://arxiv.org/abs/2611.35985}.

\bibitem[Zho26]{zhou26}
G. Zhou.
\newblock Quadratic-Time Barriers from Self-Referential SAT.
\newblock arXiv:2611.07308, 2026.
\newblock \url{https://arxiv.org/abs/2611.07308}.

\bibitem[ZWW$^{+}$26]{zhou-independence}
G. Zhou, B. Wang, J. Wang, and K. Xu.
\newblock Solution independence and self-referential instances.
\newblock arXiv:2605.02174, 2026.
\newblock \url{https://arxiv.org/abs/2605.02174}.
\end{thebibliography}
\endgroup
\end{document}